\documentclass[10pt]{article}
\usepackage[utf8]{inputenc}
\usepackage[T1]{fontenc}
\usepackage[british]{babel}
\usepackage[top=2.3cm,bottom=2.3cm,left=1.7cm,right=1.7cm,columnsep=0.7cm]{geometry}
\usepackage{times,amsmath,amssymb}
\usepackage{booktabs}
\usepackage{graphicx}
\usepackage[font=small,labelfont=bf]{caption}
\usepackage{microtype}
\usepackage{comment}
\usepackage{todonotes}
\setuptodonotes{inline}
\usepackage[numbers,sort&compress]{natbib}
\usepackage[hidelinks,breaklinks=true]{hyperref}
\newcommand{\dd}{\mathrm{d}}

\newcommand*{\veps}{\varepsilon}

\renewcommand*{\Phi}{\varPhi}

\newcommand*{\RR}{\ensuremath{\mathbb{R}}}

\newcommand*{\bfx}{\ensuremath{\mathbf{x}}}

 \let\epsilon\veps
 
\title{Sub-Grid Integration of Narrow Edge Current Profiles for Free-Boundary Tokamak Equilibrium Calculations}
\author{%
    C.~Hei\ss{}, F.~Carpanese and A.~Merle\\[0.4em]
    {\small École Polytechnique Fédérale de Lausanne (EPFL),
    Swiss Plasma Center (SPC), Lausanne, Switzerland}\\
    {\small\texttt{cosmas.heiss@epfl.ch}}
}
\date{}

\begin{document}
\maketitle
\begin{abstract}
Narrow current profile features in the plasma edge associated with H-mode pedestals pose a challenge for free-boundary tokamak equilibrium solvers operating on Cartesian grids. Barycentric evaluation of the toroidal current density or simple quadrature rules can lead to convergence problems and a dependence of the predicted dynamic plasma response on grid alignment. Traditionally, these cases require finer grids or adaptive refinement, often at the cost of computational speed. Exploiting the spatial smoothness of the poloidal flux, we present a sub-grid profile integration method to accurately account for sharp features in plasma profiles. We show that while cell-wise integration of the toroidal current density significantly improves solver performance and handling of non-zero edge currents, the resulting dynamic plasma response can remain sensitive to the position of the plasma relative to the computational grid. To address this, we additionally introduce a cloud-in-cell formulation that preserves the first-order spatial moments of the current distribution. Both methods are implemented in the MEQ equilibrium code suite. We demonstrate reduced grid sensitivity of vertical instability growth rate predictions for a synthetic TCV plasma and illustrate the impact of localized edge currents on the plasma boundary in ITER-like equilibria.
\end{abstract}\vspace{1em}

\section{Introduction}
\begin{figure}
    \centering
    \includegraphics[width=1.0\linewidth]{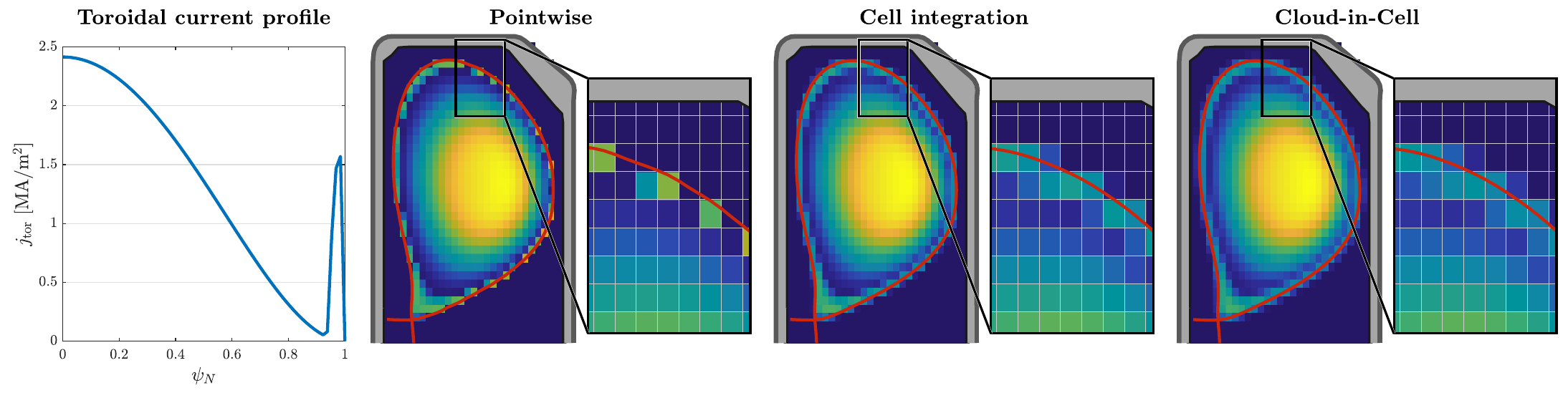}
    \caption{Discretization of a narrow edge current peak for a fictitious TCV plasma. The left panel shows the current density profile in terms of the normalized poloidal flux $\psi_N$. The enlarged views of the upper plasma edge illustrate the spatial aliasing associated with pointwise evaluation, resulting in isolated regions of high current density along the separatrix (red). Both the \textit{Cell integration} method and the \textit{Cloud-in-Cell} method resolve these aliasing issues.}
    \label{fig:aliasing}
\end{figure}

Most modern tokamak fusion power plant designs rely on the high plasma performance achieved in H-mode \citep{demo_baseline_thingy, arcscenario, Logan_2025_elm_suppression} by providing steep pressure gradients in the plasma edge. 
Such pressure gradients can give rise to significant localized edge peaking in the current density profile.
Narrow profile features may be underresolved by free-boundary Grad-Shafranov equilibrium solvers operating on Cartesian grids (see Figure~\ref{fig:aliasing}). A related difficulty arises when the toroidal current density assumes a non-zero value at the last closed flux surface (LCFS), resulting in a discontinuity of the current density across the plasma boundary.

Both discontinuous current profiles and current profiles featuring narrow edge peaking can significantly impair the convergence of nonlinear equilibrium solvers. Specifically, this problem arises when small variations in the equilibrium between solver iterations lead to large changes in the discretized current distribution. Such convergence issues are particularly problematic in numerically challenging scenarios, for example when modeling transitions from limited to diverted plasma configurations with a non-zero edge current.

Even when convergence is achieved, inaccuracies in the discretized current distribution may lead to shape discrepancies in equilibrium reconstruction, the computation of inadequate coil current values from inverse solvers, and improperly tuned magnetic controllers based on inaccurate predictions of the dynamic plasma response.
Furthermore, issues with narrow equilibrium profile features also arise when coupling free-boundary equilibrium solvers to 1D transport solvers like RAPTOR \citep{RAPTOR_code}, TORAX \citep{torax2024arxiv} or ASTRA \citep{astra}. While these issues are in practice often addressed ad hoc, e.g. by smoothing profiles \citep{welander} or forcing the current density to zero at the edge, this can lead to significant inaccuracies, especially in reactor-scale devices where the plasma edge is increasingly thin compared to the plasma size.

Currently, many free-boundary equilibrium solvers rely on point-evaluations of equilibrium profiles \citep{moret2015, heiss2026fge, create_nl_paper, cedres_feeqs_paper, feqis_paper, freegsnake, tokamaker}. Some solvers try to alleviate issues caused by non-zero edge currents using cut-cell algorithms, explicitly reconstructing the plasma edge inside a cell \citep{cedres_feeqs_paper}. A more elaborate approach for the treatment of fine current profile features at the plasma edge is taken by the FRIDA code \citep{frida}, which combines a high-order quadrature with an edge-adaptive integration strategy. However, even when the intersection of the plasma domain with each grid cell is determined accurately, quadrature rules based on a fixed number of point-evaluations may still fail to resolve sufficiently narrow profile features or discontinuities.
The authors of CREATE-FXB \citep{createfxb} take a different approach, exploiting the higher regularity of profile primitives to avoid the evaluation of possibly discontinuous equilibrium profiles altogether.
While this approach improves the representation of narrow current features, its application to free-boundary equilibria with non-zero edge currents and the evaluation of the corresponding linearized plasma response fall outside the scope of their study.

In this work, we present a method based on analytic integration to accurately compute the toroidal current in each grid cell, even when current density profile features are narrower than the grid spacing.
We subdivide grid cells into triangular subcells on which the poloidal flux is assumed to be affine, allowing us to evaluate profile integrals using divided differences of higher-order primitives.
This method does not require explicit tracking of the LCFS within each cell to produce a smooth response of the discretized current density with plasma displacement, even for non-zero edge currents. We present two integration schemes: first, a simple cell-wise integration of toroidal currents, second, we present a cloud-in-cell formulation that computes for each cell a weighted average of the surrounding current density. This approach preserves first-order moments, accurately accounting for subgrid displacements of narrow current profile features.

Both methods are implemented in the MEQ suite of codes, making this feature available for the LIUQE reconstruction code \citep{moret2015}, the FBT inverse solver \citep{FBT_code} and the FGE evolutive solver \citep{heiss2026fge}. Furthermore, we believe our approach to be easily adaptable to other existing codes, only requiring alterations to the computation of the current density map from plasma profiles. As our numerical integration scheme is based on a local triangulation, it can be additionally adapted to finite-element based solvers with triangular grids.

We present numerical examples for TCV and an analytically defined fictitious tokamak ``Anamak'' (see \citep{heiss2026fge}), demonstrating improved Newton solver performance and improved accuracy of vertical growth rate computations. Finally, we use our implementation to illustrate the implication of significant edge current peaking on an ITER-like plasma.

\section{Current Density Integration}
\label{sec:current_density_int}

In MEQ, using the COCOS 17 \citep{cocos} coordinate convention, the toroidal current density inside the plasma volume is given by
\begin{equation*}
    j_{\phi} = 2\pi \left(R p'(\psi) + \frac{1}{\mu_0 R} TT'(\psi)\right), \  \text{with }\ p'= \sum_{g \in \mathcal{G}} a_{g,p}\, g(\psi),\ \ TT' = \mu_0 \sum_{g\in \mathcal{G}} a_{g,T}\, g(\psi),
\end{equation*}
where $\psi$ is the poloidal flux and $p$, $T$ are the flux functions for plasma pressure and the covariant toroidal magnetic field component ($T = R B_\phi$). These equilibrium profiles are discretized by a finite set of profile basis functions with the coefficient vector $(a_{g,p}, a_{g,T})$.
The toroidal current density constitutes the source term of the Grad–Shafranov equation,
\begin{equation}
    \Delta^*\psi = -2\pi\mu_0 R j_\phi,
\end{equation}
and determines the plasma contribution to the poloidal flux at the external conductors. As the current density itself depends on the poloidal flux, its discretization is an integral part of the nonlinear equilibrium problem.

In the former MEQ discretization, the current associated with each grid cell is approximated by evaluating the equilibrium profiles at its barycentre. We propose two alternative discretizations which differ in how the continuous toroidal current distribution is mapped onto the computational grid.

In the first approach, referred to as \textit{Cell integration}, each grid cell $C_i$ is assigned the total toroidal current flowing through it,
\begin{equation}
\label{eq:simple_integral}
    I_{C_i} = \int_{C_i} j_\phi(R,Z)\, \dd R \dd Z
    = 2\pi \left(\sum_{g\in\mathcal{G}} a_{g,p} \int_{C_i} R g(\psi(R,Z))\, \dd R \dd Z + \sum_{g\in\mathcal{G}} a_{g,T} \int_{C_i} \frac{1}{R} g(\psi(R,Z))\, \dd R \dd Z\right).
\end{equation}
While this approach accurately accounts for the total current within each grid cell, a small displacement of a localized current peak entirely contained within a cell leaves its integrated current unchanged. Consequently, such displacements and their effect on surrounding conductors are missing when solving for the dynamic behaviour of the plasma.

To retain information about subgrid displacements, we introduce a second approach, referred to as \textit{Cloud-in-Cell}, which assigns currents to the grid using a bilinear weighting function \citep{cloud_in_cell}.
\begin{equation}
\label{eq:weighted_currents}
    I_{C_i,w} = \int_{\RR^+ \times \RR} j_\phi(R,Z) w_i(R,Z)\, \dd R \dd Z, \ \ 
    w_i(R,Z) = \max\left(1 - \frac{|R - R_{C_i,bary}|}{\Delta R},0\right) \max\left(1 - \frac{|Z - Z_{C_i,bary}|}{\Delta Z},0\right),
\end{equation}
where $\Delta R$ and $\Delta Z$ are given by the radial and vertical extent of the rectangular cells. The weighting function $w_i$ extends slightly beyond each cell up to the neighbouring cell centers and ensures that first-order moments of the underlying current density distribution are conserved in the discretization \citep[Chapter~5]{hockneyEastwood1988}.

The numerical challenge common to both approaches is the accurate evaluation of these spatial integrals. 
Exploiting the smooth spatial variation of the poloidal flux, we subdivide each grid cell into regular triangular subcells and approximate the flux by an affine function within each subcell.
With this assumption, we integrate the plasma
profiles exactly using the Hermite–Genocchi formula \citep{Hermite_divided_diff, genocchi1878, deBoor2005} and pre-computed basis function primitives.

With $G^{(n)}$ being the $n$-th primitive of $g$ and with the nodal values of the poloidal flux on the triangular cell $\mathcal{T}_j$ being given by $\psi_{j,1}, \psi_{j,2}, \psi_{j,3}$, we use
\begin{equation}
\label{eq:simple_genocchi_formula}
    I_{g,\mathcal{T}_j} = \int_{\mathcal{T}_j} g(\psi(R,Z)) \dd R \dd Z = \frac{2 |\mathcal{T}_j|}{\psi_{j,3} - \psi_{j,1}} \left(\frac{G^{(2)}g(\psi_{j,3}) - G^{(2)}g(\psi_{j,2})}{\psi_{j,3} - \psi_{j,2}} - \frac{G^{(2)}g(\psi_{j,2}) - G^{(2)}g(\psi_{j,1})}{\psi_{j,2} - \psi_{j,1}} \right),
\end{equation}
where divided differences are replaced by derivatives if nodal values of the poloidal flux coincide.
Approximating the radial dependence of $j_\phi$ on $p'$ and $TT'$ within each triangle $\mathcal{T}_j$ using the barycentric value $R_{j,\text{bary}}$ with
\begin{equation}
    \int_{\mathcal{T}_j} j_\phi\, \dd R \dd Z
    \approx 2 \pi R_{j,bary} \int_{\mathcal{T}_j} p'(\psi) \dd R \dd Z + \frac{2 \pi}{\mu_0 R_{j,bary}} \int_{\mathcal{T}_j} TT'(\psi) \dd R \dd Z,
\end{equation}
we arrive at an approximate expression for the integral $I_{C_i}$:
\begin{equation}
    I_{C_i} \approx 2 \pi \sum_{\mathcal{T}_j \subseteq C_i} \sum_{g \in \mathcal{G}} \left(R_{j,\text{bary}}\, a_{g,p} + \frac{1}{R_{j,\text{bary}}} a_{g,T}  \right) I_{g,\mathcal{T}_j}.
\end{equation}

To arrive at a similar approximation for the weighted integral $I_{C_i,w}$ in \eqref{eq:weighted_currents}, we additionally require the computation of higher order moments on each triangle:
\begin{equation}
\label{eq:high_order_ints}
\begin{aligned}
    I^{(R)}_{g,\mathcal{T}_j} &= \int_{\mathcal{T}_j} (R - R_{j,\text{bary}})g(\psi(R,Z)) \dd R \dd Z, \\
    I^{(Z)}_{g,\mathcal{T}_j} &= \int_{\mathcal{T}_j} (Z - Z_{j,\text{bary}})g(\psi(R,Z)) \dd R \dd Z,\\
    I^{(R,Z)}_{g,\mathcal{T}_j} &= \int_{\mathcal{T}_j} (R - R_{j,\text{bary}})(Z - Z_{j,\text{bary}})g(\psi(R,Z)) \dd R \dd Z.
\end{aligned}
\end{equation}
Similarly to equation~\eqref{eq:simple_genocchi_formula}, these are analytically evaluated using a divided difference formula based on profile primitives (see Appendix~\ref{apx:first_order_moments}).

In the MEQ implementation, the mixed second-order moment $I^{(R,Z)}_{g,\mathcal{T}}$ for each triangular subcell is neglected to reduce computational cost and avoid higher-order divided differences. This approximation still preserves the first-order spatial moments exactly (see Appendix~\ref{apx:first_order_moments}). Furthermore, the bilinear weighting when assembling $I_{C_i,w}$ from subcell contributions retains the dependence on the product of radial and vertical offsets, thus approximating the mixed second-order moment at the grid-cell level.

Both the \textit{Cell integration} and \textit{Cloud-in-Cell} approaches directly account for partial overlap between the plasma and the grid cells without requiring explicit knowledge of the LCFS within the cell. Instead, each profile basis function is trivially extended to return zeros beyond the range of flux values between the magnetic axis and the plasma boundary, resulting in a response that changes continuously with plasma displacement.
Near active X-points, however, the same poloidal flux values may occur both inside the plasma and in the private flux region. Consequently, evaluating the profile basis functions based on local flux values alone may lead to spurious current contributions from subcells lying partially or entirely within the private flux region.
To address this, we adopt the approach used for plasma domain identification in MEQ, whereby an admissible domain $D_{valid}$ is constructed from the intersection of half-spaces defined by the X-point Hessians \citep{moret2015}. Instead of explicitly integrating over the resulting cut cells, we approximate each subcell contribution by scaling it with the fraction of its area contained within the admissible domain:
\begin{equation}
    I^{cut}_{g,\mathcal{T}_j} = I_{g,\mathcal{T}_j} \frac{|\mathcal{T}_j \cap D_{valid}|}{|\mathcal{T}_j|}.
\end{equation}
Despite its simplicity, this approximation offers multiple advantages in practice. First, the fractional overlap of a triangular subcell and a half-space is efficiently computed using a divided difference formula \citep{ali1973, gerber1981}. Furthermore, $I^{cut}_{g,\mathcal{T}_j}$ varies continuously with the X-point location and the corresponding Jacobians are easily evaluated using the chain rule, facilitating its use in Newton methods. Lastly, this approximation yields the exact integrated current for a spatially constant $j_\phi$ and is therefore well suited to the vicinity of X-points where flux gradients approach zero.

For both presented approaches, the support of the discretized current density may extend beyond the plasma and even beyond the limiter as a grid cell whose center lies outside the limiter contour might still be assigned a non-zero toroidal current if it partially overlaps the plasma.
For the \textit{Cloud-in-Cell} method, even cells lying entirely outside the plasma may receive current contributions, as the current density at each point is distributed among the four surrounding cell centers. In this case, consistently preserving the first-order spatial moments of currents in the plasma edge requires the computational grid to extend slightly beyond the limiter contour.

Irrespective of the treatment of the plasma boundary, evaluating subcell integrals through repeated divided difference formulas requires care when handling arbitrarily close nodal flux values.
We found that even with analytically exact basis function primitives, floating-point errors can lead to significant inaccuracies. To address this issue, we choose to represent the basis functions and their primitives as piecewise polynomials.
Whenever two flux values lie within the same interpolation interval, the polynomial representation allows for analytic cancellations in the divided difference formulas, avoiding divisions by the flux difference entirely. For two close flux values falling into two neighbouring interpolation intervals, a similar procedure is applied by introducing the shared knot as an intermediate evaluation point (see Appendix~\ref{apx:stable_evaluation}). Together, these cases allow for a numerically stable evaluation of divided differences, even when the flux differences are smaller than the interpolation grid spacing.

\section{Numerical Results}

Both the \textit{Cell integration} and \textit{Cloud-in-Cell} integration schemes have been implemented in the MEQ code suite as precompiled C routines. In the following, we investigate the impact of the current density discretization on the convergence of the Newton solver in the presence of narrow edge current peaking. We further assess the grid sensitivity of vertical instability growth rate predictions for a TCV plasma and illustrate the importance of resolving localized edge currents for the prediction of plasma geometry in ITER-like equilibria. Unless stated otherwise, all results presented in this section were obtained using a subdivision of each grid cell into 32 triangular subcells. However, we found the results to be largely insensitive to the number of subdivisions, with a reduction to 8 triangles per cell typically changing individual cell currents by only a few percent.

\begin{figure}
    \centering
    \includegraphics[width=1.\linewidth]{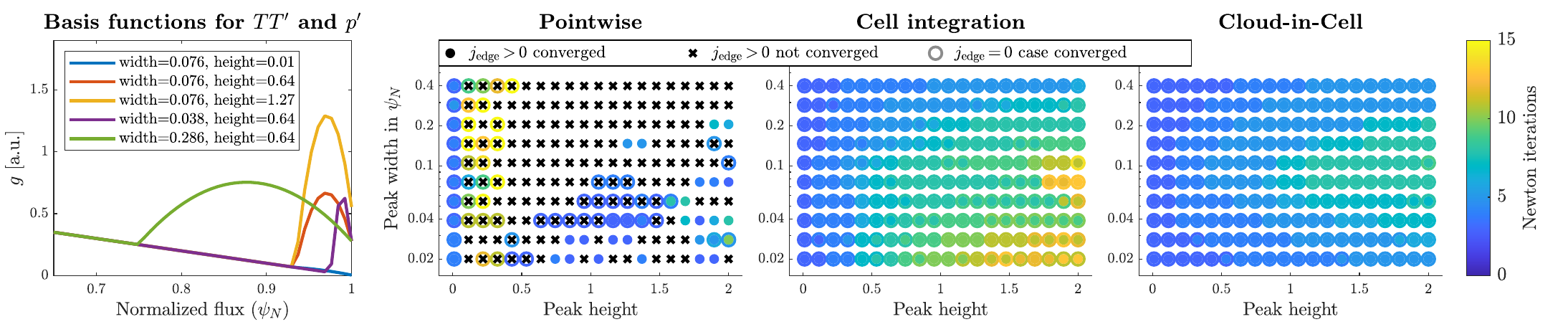}
    \caption{Convergence study scanning over edge current peak height and width for the fictitious circular plasma of Anamak\#1 (see \citep{heiss2026fge}) on a $(33\times 32)$ grid. Five example edge profiles are shown in the left panel. The plasma profiles are tabulated at \(128\) equally spaced values of the normalized poloidal flux \(\psi_N\). The three panels on the right show Newton solver convergence for the static free-boundary problem using pointwise evaluation, \textit{Cell integration}, and \textit{Cloud-in-Cell}, respectively. The peak width is plotted on a logarithmic scale along the vertical axes. Filled circles and crosses indicate convergence and non-convergence, respectively.
    Open circles indicate convergence when the last tabulated value of each basis function is manually set to zero ($j_{\mathrm{edge}}=0$).}
    \label{fig:convergence}
\end{figure}

We first investigate the convergence of the Newton solver for a fictitious circular plasma (Anamak\#1, see \citep{heiss2026fge}) by independently varying the height and width of a localized edge peak in the basis functions representing \(p'\) and \(TT'\). Figure~\ref{fig:convergence} shows that the standard barycentric evaluation implemented in MEQ frequently fails to converge for profiles with a non-zero edge value. Enforcing a zero edge value of the profile basis functions to avoid the associated discontinuity only moderately extends the range of profiles for which convergence is obtained. Both the \textit{Cell integration} and \textit{Cloud-in-Cell} schemes converge for all cases with the \textit{Cloud-in-Cell} discretization requiring consistently fewer Newton iterations.
For this study, computational performance was assessed on the standard $33\times32$ Anamak grid. For a subdivision into \(8\) triangles per cell, the average computational cost per Newton iteration increases relative to barycentric evaluation by factors of \(1.66\) and \(1.92\) for \textit{Cell integration} and \textit{Cloud-in-Cell}, respectively. With \(32\) triangles per cell, these factors rise to \(5.43\) and \(5.62\), respectively.
An additional figure showing results from the same study on a finer $65\times 64$ grid is shown in Appendix~\ref{apx:extra_figures}.

\begin{figure}
    \centering
    \includegraphics[width=1.\linewidth]{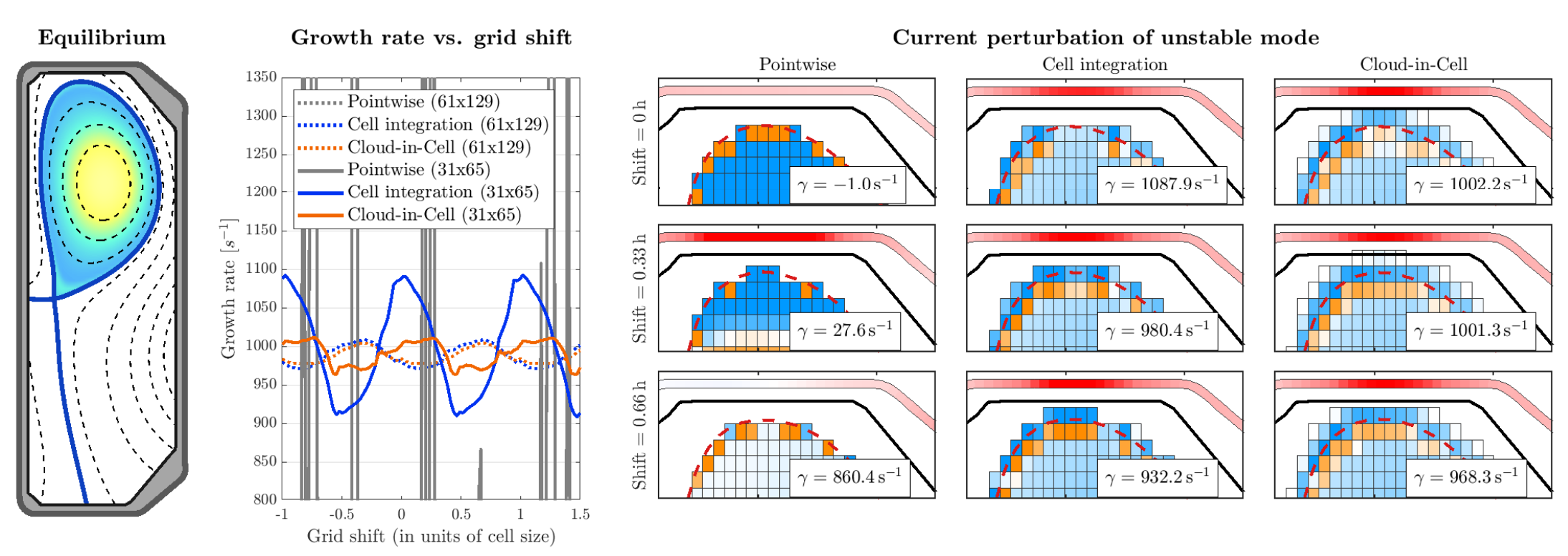}
    \caption{Sensitivity of the vertical instability growth rate $\gamma$ to grid alignment for a synthetic equilibrium based on TCV\#55555 (left) with an edge current fraction of ca. $5\%$. 
    The center panel shows growth rates computed by FGE~\citep{heiss2026fge} on the standard TCV grid (solid) and a refined grid (dotted) using pointwise evaluation, \textit{Cell integration}, and \textit{Cloud-in-Cell}. Predictions for the unstable eigenmode using the pointwise profile evaluations exhibit extreme variations and extend beyond the range displayed. The right panels show the structure of the toroidal current perturbation associated with the most unstable eigenmode on the standard $31\times 65$ grid for three different grid displacements. Blue and orange indicate the sign of the non-zero toroidal plasma current perturbation with the red shading of the wall showing the induced vessel current response.}
    \label{fig:growthrate}
\end{figure}

To investigate the sensitivity of the linearized plasma response to grid alignment in the presence of a narrow edge current peak, we consider a fictitious TCV plasma located near the upper vessel wall. We vertically displace the computational grid while keeping the prescribed plasma, vessel and coil positions fixed.
Figure~\ref{fig:growthrate} shows the resulting vertical instability growth rates as predicted by FGE. We consider two grid sizes: the standard TCV computational grid and a refined grid with twice the resolution in each spatial direction. For each grid displacement, the equilibrium is re-converged, allowing for small discretization-dependent variations in the equilibrium itself.
We observe that the standard barycentric evaluation fails to consistently capture the plasma response entirely, with the \textit{Cell integration} approach featuring a considerable modification of the vertical growth rate depending on grid alignment. This variation is reduced significantly by the \textit{Cloud-in-Cell} scheme which yields growth rates comparable to those obtained on the fine grid.
The reason for this is illustrated by the current perturbations associated with the vertical eigenmode shown in Figure~\ref{fig:growthrate}.
A small displacement of a narrow current peak entirely contained within a grid cell leaves its cell-integrated current unchanged. Consequently, the displacement is absent from the discrete current response in the \textit{Cell integration} case,
reducing the displacement-induced change to the poloidal flux at the external conductors.
The resulting weaker stabilizing response of the induced vessel currents thus leads to a higher predicted vertical growth rate. The \textit{Cloud-in-Cell} scheme retains information about this displacement through the preservation of first-order spatial moments, yielding a more consistent growth rate prediction.

\begin{figure}
    \centering
    \includegraphics[width=0.65\linewidth]{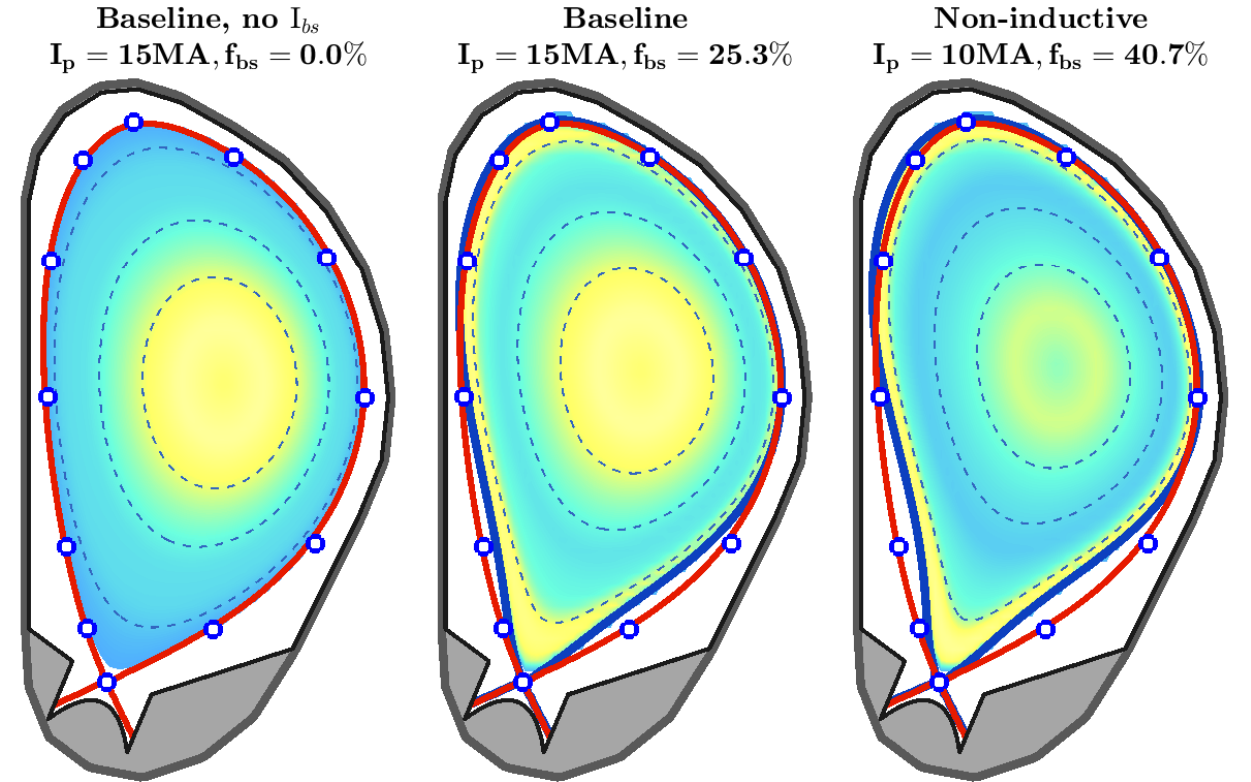}
    \caption{
    ITER-like equilibria computed using FBT \citep{FBT_code}. The edge bootstrap current accounts for \(0\%\) (left) and \(25.3\%\) (centre) of the total plasma current in the two \(15\,\mathrm{MA}\) equilibria and \(40.7\%\) in the illustrative \(10\,\mathrm{MA}\) non-inductive case (right). For each case, coil currents are optimized to best match the shape given by the blue circles. The colormap indicates the toroidal current density and the red contour shows the reference separatrix contour. The maximum deviations of the LCFS from the reference contour are \(27.7\,\mathrm{cm}\) (centre) and \(37.5\,\mathrm{cm}\) (right).}
    \label{fig:iter}
\end{figure}

Finally, we investigate the influence of localized edge current peaking on plasma geometry using the inverse free-boundary equilibrium solver FBT \citep{FBT_code}. Figure~\ref{fig:iter} shows three ITER-like equilibria with different contributions of edge bootstrap current. In each case, the poloidal field coil currents are optimized to reproduce a common reference shape.
The basis functions are chosen to roughly match the current profile presented in \citep{iter_jprof}, with the reference equilibrium being computed for a plasma current of $15\,\mathrm{MA}$ without edge current peaking. Introducing an edge bootstrap current contribution of ca. $25\%$ of the total plasma current results in a pronounced pinching of the separatrix near the X-point. Despite optimizing the shape to fit the reference, the LCFS deviates from the reference contour by more than $27\,\mathrm{cm}$, resulting in significant changes to the plasma-wall gaps in the lower half of the vessel.
We note that the FBT optimization includes an exact constraint on the X-point position. While relaxing this constraint may lead to a better fit of the overall LCFS, the X-point will shift towards the divertor, changing strike-point positions and angles.
The third equilibrium represents a more extreme illustrative case with an edge bootstrap current contribution of ca. $40\%$ and a lower overall plasma current.
For this case, the equilibrium exhibits a very pronounced deformation of the plasma boundary with shape deviations from the reference reaching $37\,\mathrm{cm}$. While the edge current profiles considered here are chosen for illustrative purposes, they highlight the importance of retaining localized edge current features in free-boundary equilibrium calculations, particularly when assessing plasma-wall clearances in reactor-relevant configurations.
Furthermore, changes to the LCFS geometry might in turn influence the physical processes governing pedestal structure and hence the edge current profile. Future work should investigate self-consistent solutions by coupling free-boundary equilibrium solvers with 1D transport codes incorporating pedestal models such as EPED \citep{snyder2011eped}.

\section{Conclusion}

We presented two integration schemes for the accurate treatment of localized current density features in free-boundary tokamak equilibrium calculations. Both methods substantially improve the robustness of Newton-based equilibrium solvers in the presence of narrow edge current peaks.

Our results demonstrate that a cell integration approach allows for reasonable estimates of vertical instability growth rates in the presence of narrow edge current peaks. By additionally preserving the first spatial moments of the current distribution, a cloud-in-cell approach ensures a more consistent representation of the linearized plasma response, considerably reducing the grid sensitivity of vertical instability growth rate predictions with little additional computational costs. The improved linearized response also benefits nonlinear solver convergence, partially compensating for the additional complexity associated with the evaluation of higher-order moments.

While both methods have been implemented in the MEQ code suite, the underlying integration approach is largely independent of the equilibrium solver formulation. In particular, its reliance on local triangular subdivisions makes it readily applicable to other finite-difference and finite-element discretizations.

\clearpage

\subsection*{Acknowledgements}
\vspace*{-0.2cm}
This work was supported in part by the Swiss National Science Foundation.

\bibliographystyle{unsrtnat}
\bibliography{references}
\clearpage
\appendix

\section{Evaluation of Cloud-in-Cell moments}
\label{apx:first_order_moments}
In our implementation, each triangular subcell is contained within a rectangle spanned by the centers of four neighbouring grid cells. Consequently, all contributing weighting functions \(w_i\) are bilinear within each such subcell and are hence exactly described by their second-order expansion. For an arbitrary integrable function \(h\), the weighted integral in \eqref{eq:weighted_currents} can therefore be expressed in terms of the moment integrals introduced in \eqref{eq:high_order_ints}:
\begin{equation}
\label{eq:integral_in_terms_of_integrals}
\begin{aligned}
    &\int_{\RR^+ \times \RR} h(\bfx) w_i(\bfx) \dd \bfx \\
    &= \sum_j  \int_{\mathcal{T}_j} h(\bfx) \Big(w_i(\bfx_{j,bary}) + \frac{\partial w_i}{\partial R}(\bfx_{j,bary}) (R - R_{j,bary}) + \frac{\partial w_i}{\partial Z}(\bfx_{j,bary}) (Z - Z_{j,bary}) \\
    &\qquad\qquad + \frac{\partial^2 w_i}{\partial R \partial Z}(\bfx_{j,bary}) (R - R_{j,bary})(Z - Z_{j,bary})\Big) \dd \bfx\\
    &= \sum_j \left[w_i(\bfx_{j,bary}) I_{h,\mathcal{T}_j} + \frac{\partial w_i}{\partial R}(\bfx_{j,bary}) I^{(R)}_{h,\mathcal{T}_j} + \frac{\partial w_i}{\partial Z}(\bfx_{j,bary}) I^{(Z)}_{h,\mathcal{T}_j} + \frac{\partial^2 w_i}{\partial R \partial Z}(\bfx_{j,bary}) I^{(R,Z)}_{h,\mathcal{T}_j} \right].
\end{aligned}
\end{equation}

Furthermore, to arrive at the divided difference expressions for $I^{(R)}_{g,\mathcal{T}}$, $I^{(Z)}_{g,\mathcal{T}}$ used in our implementation, we exploit the regular subdivision of rectangular cells into triangles.
For a triangular subcell at $\left(\bfx, \bfx + (\Delta R,0), \bfx +(\Delta R,\Delta Z)\right)$ with flux values $(\psi_1,\psi_2,\psi_3)$, the expressions read
\begin{align}
    I^{(R)}_{g,\mathcal{T}} &= \Delta R \left[
    \frac{1}{3} I_{g,\mathcal{T}}
    - \frac{2 |\mathcal{T}|}{\psi_3 - \psi_2}\left(
    \frac{G^{(3)}(\psi_3) - G^{(3)}(\psi_1)}{(\psi_3 - \psi_1)^2}
    - \frac{G^{(2)}(\psi_1)}{\psi_3 - \psi_1}
    - \frac{G^{(3)}(\psi_2) - G^{(3)}(\psi_1)}{(\psi_2 - \psi_1)^2}
    + \frac{G^{(2)}(\psi_1)}{\psi_2 - \psi_1}
    \right)\right],\\
    I^{(Z)}_{g,\mathcal{T}} &= \Delta Z \left[
    \frac{2 |\mathcal{T}|}{\psi_2 - \psi_1}\left(
    \frac{G^{(3)}(\psi_2) - G^{(3)}(\psi_3)}{(\psi_2 - \psi_3)^2}
    - \frac{G^{(2)}(\psi_3)}{\psi_2 - \psi_3}
    - \frac{G^{(3)}(\psi_1) - G^{(3)}(\psi_3)}{(\psi_1 - \psi_3)^2}
    + \frac{G^{(2)}(\psi_3)}{\psi_1 - \psi_3}
    \right) - \frac{1}{3} I_{g,\mathcal{T}}\right].
\end{align}

The omission of the mixed moment integral $I^{(R,Z)}_{g,\mathcal{T}}$ slightly alters the currents assigned to individual grid cells. However, its contribution to the first-order spatial moments of the discretized current distribution vanishes. To show this, we consider the first-order moment of an arbitrary $h$, where the linear reproduction property of the Cloud-in-Cell weighting functions \citep{cloud_in_cell} implies
\begin{align}
\label{eq:h_fo_moment}
    &\int_{\RR^+ \times \RR} \bfx h(\bfx) \dd x = \sum_{i} \bfx_i \int_{\RR^+ \times \RR} h(\bfx) w_i(\bfx) \dd\bfx.
\end{align}
Substituting \eqref{eq:integral_in_terms_of_integrals}, the contribution of the mixed moment integrals is given by
\begin{align}
    \sum_i \bfx_i \sum_{j} \frac{\partial^2 w_i}{\partial R \partial Z}(\bfx_{j,bary}) I^{(R,Z)}_{h,\mathcal{T}_j} = \sum_{j} I^{(R,Z)}_{h,\mathcal{T}_j} \sum_i \bfx_i \frac{\partial^2 w_i}{\partial R \partial Z}(\bfx_{j,bary}).
\end{align}
However, it follows from the linear reproduction property of the weighting functions \citep{cloud_in_cell} that:
\begin{align*}
    \sum_i \bfx_i \frac{\partial^2 w_i}{\partial R \partial Z}(\bfx_{j,bary}) =\left.\frac{\partial^2 }{\partial R \partial Z}\right|_{\bfx=\bfx_{j,bary}}\left(\sum_i \bfx_i w_i(\bfx)\right)=\left.\frac{\partial^2 }{\partial R \partial Z}\right|_{\bfx=\bfx_{j,bary}}\left(\bfx\right) = 0.
\end{align*}
Hence, neglecting the mixed moment integrals $I^{(R,Z)}_{h,\mathcal{T}}$ still preserves the first-order moments \eqref{eq:h_fo_moment} of an arbitrary $h$.
The generality of $h$ implies that this conservation property not only holds for the entire current distribution of the plasma but also for individual local contributions, such as narrow current peaks entirely contained within a single grid cell.

\section{Numerically stable evaluation of divided differences}
\label{apx:stable_evaluation}

The evaluations of the divided differences in Section~\ref{sec:current_density_int} and Appendix~\ref{apx:first_order_moments} require special care when two or more nodal flux values approach one another. In particular, defining $\delta=\psi_1 - \psi_2$, we encounter expressions of the form
\begin{align}
    D_1(\psi_1,\psi_2) &= \frac{G^{(2)}(\psi_1) - G^{(2)}(\psi_2)}{\delta},\\
    D_2(\psi_1,\psi_2) &= \frac{G^{(3)}(\psi_1) - G^{(3)}(\psi_2) - \delta G^{(2)}(\psi_2)}{\delta^2}.
\end{align}
Direct evaluation quickly becomes sensitive to floating-point errors for sufficiently small $\delta$.
In our implementation, profile basis functions $g$ are represented as piecewise linear functions with their primitives obtained by successive analytical integration, yielding a piecewise quartic representation of $G^{(3)}$. Hence, for two flux values falling into the same interpolation interval, $G^{(3)}$ in this interval is expressed as
\begin{align}
    G^{(3)}(\psi) = \sum_{k=0}^4 a_k (\psi-\psi_{ref})^k,
\end{align}
with $\psi_{ref}$ being the right endpoint of the interpolation interval.
Introducing $x_i = \psi_i - \psi_{ref}$, analytic cancellation yields
\begin{align}
    D_1(\psi_1,\psi_2) &= 2a_2 + 3a_3 (x_1 + x_2)
    + 4a_4 (x_1^2 + x_1x_2 + x_2^2),\\
    D_2(\psi_1,\psi_2) &= a_2 + a_3 (x_1 + 2x_2)
    + a_4 (x_1^2 + 2x_1x_2 + 3x_2^2).
\end{align}
Both expressions are free of divisions by flux differences and remain valid for coincident flux values.
For two flux values lying in neighbouring intervals, the divided differences can be decomposed using the shared interpolation knot. With $\psi_{\text{shared}}$ being its flux value and
\begin{align*}
    \alpha = \frac{\psi_1 - \psi_{\text{shared}}}{\psi_1 - \psi_2}, \quad \beta = \frac{\psi_{\text{shared}} - \psi_2}{\psi_1 - \psi_2},
\end{align*}
we obtain
\begin{align}
    D_1(\psi_1, \psi_2) &= \alpha D_1(\psi_1, \psi_{\text{shared}}) + \beta D_1(\psi_{\text{shared}}, \psi_2),\\
    D_2(\psi_1, \psi_2) &= \alpha^2 D_2(\psi_1, \psi_{\text{shared}}) + \beta^2 D_2(\psi_{\text{shared}}, \psi_2) + \alpha \beta D_1(\psi_{\text{shared}}, \psi_2).
\end{align}
The divided differences on the right-hand side can thereby be evaluated for each interval respectively using the polynomial expressions above. Furthermore, the factors $\alpha,\beta$ with $\alpha + \beta = 1$ remain bounded and are robustly computed. This treatment naturally extends to discontinuous profile basis functions at the plasma boundary, provided that their primitives are constructed consistently across the discontinuity.

The above expressions allow for the stable evaluation of \(D_1\) and \(D_2\). However, the integration formulas themselves involve further divided differences of these quantities. For instance, equation~\eqref{eq:simple_genocchi_formula} can be written as
\begin{equation}
I_{g,\mathcal T}=\frac{2|\mathcal T|}{\psi_3-\psi_1}
\left(D_1(\psi_3,\psi_2)-D_1(\psi_2,\psi_1)\right),
\end{equation}
which remains susceptible to cancellation errors when \(\psi_3\) approaches \(\psi_1\). To address this issue, the nodal flux values are sorted and the integration formulas are rearranged such that the denominator of the outer divided difference corresponds to the largest flux difference within the triangle. If all three flux values lie within the same interpolation interval, the resulting affine profile is integrated directly.

\clearpage
\section{Additional Figures}
\label{apx:extra_figures}
\begin{figure}[ht]
    \centering
    \includegraphics[width=1.\linewidth]{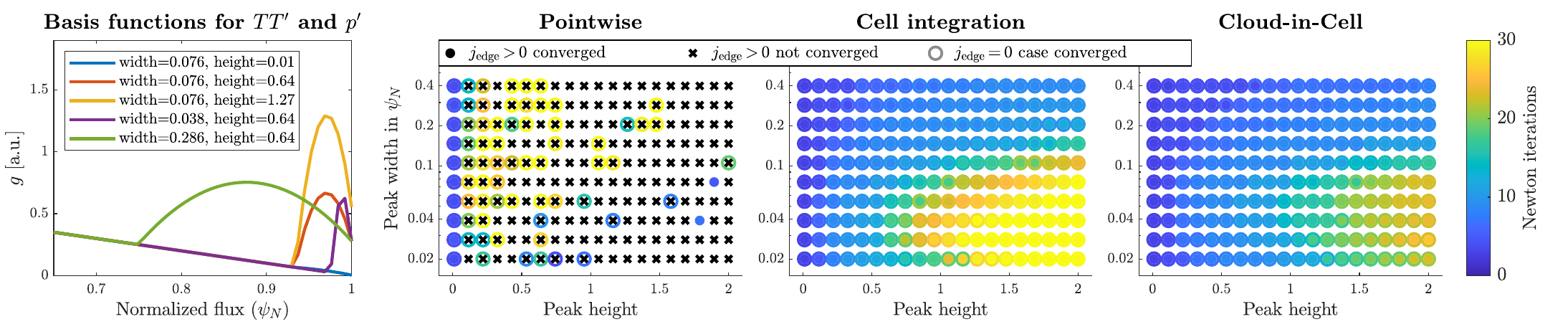}
    \caption{Convergence study scanning over edge current peak height and width for the fictitious circular plasma of Anamak\#1 (see \citep{heiss2026fge}) on a $(65\times 64)$ grid. Five example edge profiles are shown in the left panel. The plasma profiles are tabulated at \(128\) equally spaced values of the normalized poloidal flux \(\psi_N\). The three panels on the right show Newton solver convergence for the static free-boundary problem using pointwise evaluation, \textit{Cell integration}, and \textit{Cloud-in-Cell}, respectively. The peak width is plotted on a logarithmic scale along the vertical axes. Filled circles and crosses indicate convergence and non-convergence, respectively.
    Open circles indicate convergence when the last tabulated value of each basis function is manually set to zero ($j_{\mathrm{edge}}=0$).}
    \label{fig:convergence2}
\end{figure}

\end{document}